\documentclass[journal,letterpaper]{IEEEtran}
\usepackage{amsmath,amssymb,graphicx,booktabs}
\usepackage[utf8]{inputenc}
\usepackage{textcomp}

\usepackage{flushend}   

\newcommand{\vect}[1]{\boldsymbol{#1}}
\newcommand{\DM}{\mathrm{dm}}
\newcommand{\CM}{\mathrm{cm}}
\newcommand{\asterisk}{\textsuperscript{*}}

\begin{document}

\title{Switched-Inductor Energy Transfer in Asymmetric Cascades of Four-Transistor, Four-Diode Modules}

\author{Amin~Hashemi-Zadeh\asterisk, Jinshui~Zhang\asterisk, Nima~Tashakor,\\ Ehsan~Asadi, Wei~Chen, {Zhongxi~Li}, and Stephan~M.~Goetz%
\thanks{\asterisk\,Amin Hashemi-Zadeh and Jinshui Zhang contributed equally and share first authorship.}}

\markboth{HASHEMI-ZADEH et al.}{SWITCHED-INDUCTOR CONTROL OF FOUR-TRANSISTOR CASCADES}

\maketitle

\begin{abstract}
Cascaded H-bridge converters stack modules with four transistors and four diodes to achieve a fine quantisation of the output voltage. For equal module voltages, the number of voltage steps grows only linearly with the number of modules. Unequal module voltages can in principle increase the level count exponentially. With finer and finer steps, the controller must achieve and maintain the module voltages within tight limits.
Binary voltage ratios, e.g., every module with half of the voltage of the previous one, lead to rapidly decreasing energy available in the lowest-voltage modules if the same module electronics are used.
Inter-module dc/dc conversion to control the voltage and voltage sequences with small differences can overcome the problems but typically needs eight independently controllable transistors per module. 

We present a series/parallel module with only four transistors, i.e., as many as an H bridge, in such a configuration that they provide inter-module buck–boost functionality to accurately control the individual module voltages. However, the diodes in the circuit block necessary current paths and severely constrain concurrent operation of both modes. We therefore derive a switching law that holds the commanded series voltage as an inter-module inductor transfers energy and can overcome the steering diodes’ limitation.
We orthogonalise the switching-state space so that two controllers, a common-mode control for the output and a differential-mode control for the module-to-module voltage adjustment and energy exchange, can operate largely independently on the very same transistors. Our results for a six- and an eight-module system show the expected 13 and 17 output voltage levels in conventional operation. In the asymmetric mode, we achieve 65 for six and 257 voltage levels for eight modules.
\end{abstract}
\begin{IEEEkeywords}
Asymmetric cascaded H-bridge, capacitor voltage control, modular multilevel converter, series/parallel converter, switched inductor.
\end{IEEEkeywords}

\section{Introduction}

Cascaded {bridge (CB) and particularly cascaded} H-bridge (CHB) {converters} connect {lower-voltage} modules in series {for applications ranging from drives}~\cite{hammond} {and energy storage~\cite{maharjan09}} to {medical applications such as transcranial magnetic stimulation~\cite{pulse,amps,zhang2024dc,zeng2022modular}. Modular multilevel converters (MMCs) combine various cascaded bridge strings to form an overarching topology for ac/dc or ac/ac conversion}~\cite{lesnicar,perez}. The {fine voltage granularity drastically reduces the filter size and enables compact high-voltage} dc {conversion} for {offshore wind farms~\cite{perez,offshore}}. With equal {capacitor} voltages, $N$ bipolar {modules provide} $2N+1$ instantaneous levels. Modulation can {refine} the {output}~\cite{menlq}, but {each additional pair of levels still costs another module}.

{High output quality due to fine voltage resolution can reduce filter size, electromagnetic interference, and high-frequency effects in grid components and even more so in} {electric motors~\cite{tolbert}. Smaller voltage steps can reduce partial} {discharge activity in motor windings, although the rise time also matters~\cite{pd18}. Sharp common-mode voltage transients due to the large voltage steps of conventional converters drive capacitive currents through motors and their insulation materials \cite{melfi2006low,stone2007stator,cavallini2011influence} as well as their bearings~\cite{chen96,gonda,graf,sedigh}}.

Series/parallel {modular} converters {expand} the {concept of cascaded bridges and introduce additional inter-module connectivity} to {connect module capacitors temporarily in} series {or parallel, which allows charge exchange} and {enables switched-capacitor operation}~\cite{goetz,fang,seeman}. {Periodic parallel connection} can balance {capacitors} without {voltage} sensors~\cite{dist}, {equalise} batteries~\cite{battery}, and suppress {voltage} ripple~\cite{wide}. {As in switched-capacitor converters}, the {alternation between series and} parallel connection {can furthermore pump the voltage~\cite{hinago12}. However, with equal module voltages, the number of voltage levels grows only linearly with the number of modules}.

\begin{figure*}[!t]
  \centering
  \includegraphics[width=\textwidth]{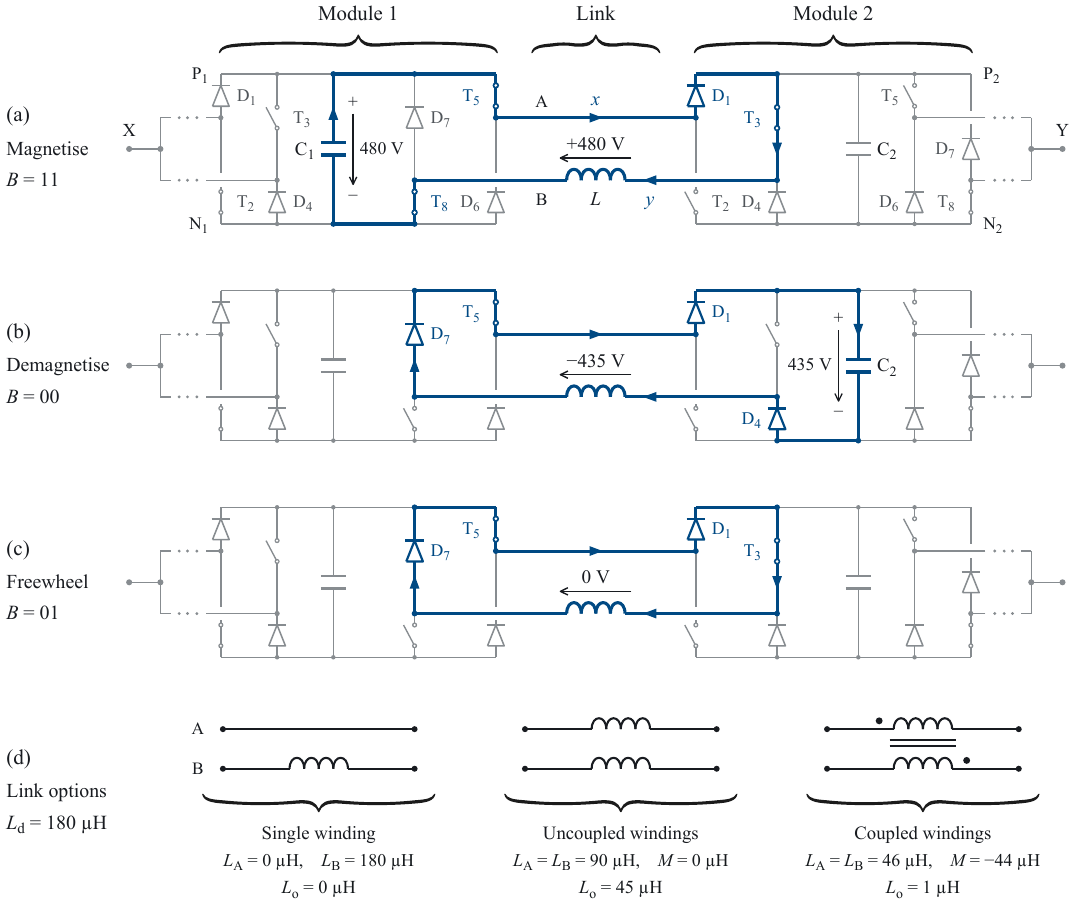}
  \caption{{Intermodule transfer at constant {series voltage} {$V_1-V_2$}. Module~1 magnetises the {inductor} in (a). {The inductor} charges Module~2 {in} (b) {and the} current freewheels {in} (c). The ellipses {indicate further modules}. Only X and Y join the {two} lines. Closed contacts denote {conducting transistors. Panel} (d) {compares} links with {the same differential inductance}.}}
  \label{fig:paths}
\end{figure*}

Unequal voltages {promise to} increase {the level count nearly exponentially}~{\cite{hybrid,corzine02,framework}}. {Most prominently, a binary sequence} $V,V/2,\ldots,V/2^{N-1}$ gives $2^N+1$ levels {between} {$-V$} {and} {$+V$. At} equal capacitance, {each} successive {module} stores only a quarter of its predecessor's energy. The {energy content of} the {later modules} thus {becomes almost negligible}. The {$n$}{th module stores only} {$4^{1-n}$} {times the energy} of {the first. Furthermore, binary sequences typically need dedicated module designs} for the {smaller voltages. An alternative uses very similar module voltages with fine differences between them so that the energy density per capacitor stays similar~\cite{hashemi}}.
{A voltage error larger than half a step can move the output closer to a neighbouring level than to the commanded level.} 

In most conventional cascaded-bridge and modular multilevel circuits, circulating currents can redistribute energy between MMC arms~\cite{balance}. {Alternatives often incorporate entire isolated high-frequency links}~\cite{pereda} {or other auxiliary circuits}~\cite{drive,lee,vasu}.
{Feed-forward modulation can set the voltage ratio~\cite{ratio09} and phase-shift modulation can regulate floating capacitor voltages~\cite{phase13}.
Furthermore, the module voltages and the commanded ac output limit the active power each bridge can exchange~\cite{power10}.}

{The combination of circulating current and modulation can balance power among unequal modules~\cite{gu} even when the high-voltage bridge switches slowly~\cite{marie14}. Voltage errors impair harmonic cancellation~\cite{townsend}. 
}

{Further work on cascaded bridge topologies discovered that with the right circuit features the structure allows both switched-capacitor operation and switched-inductor energy transfer from module to module}~\cite{lizana,port,planar}. {Each module-to-module interconnection can form a} {bidirectional} {\mbox{buck--boost} converter that operates concurrently} {with the load path~\cite{fang,lizana,rebolledo}. The common-mode currents} {in the two interconnecting lines add up to the load current.} {The differential-mode current transfers energy locally between modules}~\cite{planar,ilves}. {The dc/dc duty cycle allows} the controller {to set a wide range of module} voltage {ratios with high precision}~\cite{hashemi,lizana,libinary}. {Such inter-module dc/dc links} can {precisely maintain binary ratios} in {cascaded} bridges~\cite{libinary} and {MMCs}~\cite{limmc}. Ratios closer to unity allow interchangeable modules to {synthesise small} steps~\cite{hashemi}.

\begin{figure*}[!t]
  \centering
  \includegraphics[width=\textwidth]{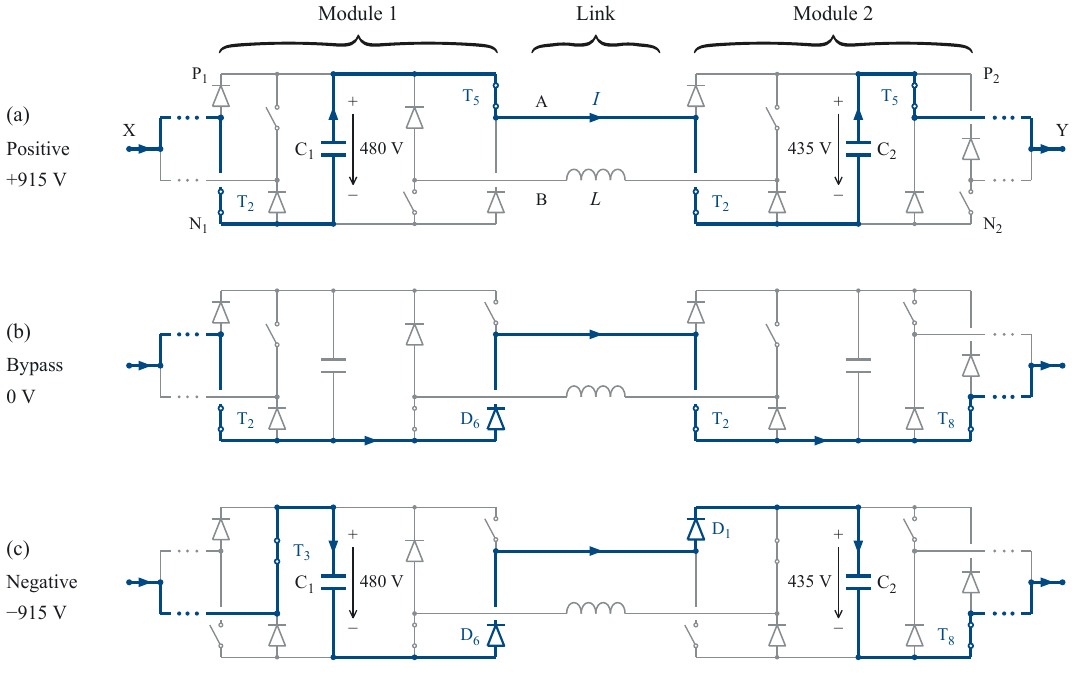}
  \caption{{Series current {path for} (a) positive insertion, ({b) bypass and} (c) negative insertion. {Both modules change their insertion together in this example. The} inductor {current freewheels in each case}.}}
  \label{fig:ac}
\end{figure*}

The double H-bridge requires eight transistors per interior module~\cite{lizana}. {As} the {parallel devices share} the {common-mode load current}, the {topology need not increase the total silicon area compared} with {an H-bridge~\cite{goetz,chopper}}. The {additional transistors still need dedicated drivers and other peripheral circuits. Topology research on conventional symmetric bridge converters suggests that there} is {still considerable potential for module circuits with fewer transistors that use diodes to achieve switched-capacitor behaviour}~\cite{chopper,zhang}. {Diode-clamped modules can balance} capacitor voltages {with fewer sensors~\cite{gao,gaolv,xu,yin} in applications ranging from static compensators~\cite{statcom} to motor drives~\cite{motor}. Both diode-clamped~\cite{diode,laps,compensated} and switch-clamped modules~\cite{switch} also allow sensorless balancing. Diode--inductor branches can equalise adjacent module voltages in a unidirectional modular dc/dc converter~\cite{dl20}. Here the controller must maintain a deliberate voltage difference despite the limited current paths that the steering diodes permit at each output level.}\space{}

\section{Converter Topology and Switching States}
\label{sec:pair}

\subsection{Module Configuration}
Figure~\ref{fig:paths} illustrates the circuit topology with only four switches per module~\cite{zhang}. Each capacitor maintains a voltage $V_j > 0$ between its positive rail~P and {negative} rail~N. Line~A connects adjacent {modules} directly, whereas Line~B incorporates an inductor $L$ (Fig.~\ref{fig:paths}(a)--(c)). Alternatively, the inductance can be spread out across both as coupled inductance, which allows different common-mode and differential-mode inductances~\cite{planar} (Fig.~\ref{fig:paths}(d)). {The common-mode inductance acts on the load current. The differential-mode inductance acts on the inter-module current.} Section~\ref{sec:magnetic} derives the resulting change in output voltage. For simplicity, we primarily consider a single inductor first.

Each module has four terminals. The string and the {inter-module} dc/dc structure can continue along the paired module ports to any number of modules (Figs.~\ref{fig:paths} and~\ref{fig:ac}).

{Every steering diode replaces a transistor and eliminates its isolated gate driver and control signal.} When a transistor in a bridge turns off, the branch current should forward-bias the diode to commutate the transistor current to the diode and connect the module terminal to the opposite module rail~\cite{zhang}. The series connection of transistors and diodes furthermore clips and limits the inductor voltage.

{Whereas double H bridges allow almost independent operation due to the possibility of an uncoupled diagonalisation in the module state space, our reduced modules' multilevel output generation and the inter-module dc/dc operation miss this independence and interact tightly.
The interaction includes that not in all output states (common mode on the level of an interconnection) every buck--boost dc/dc state (differential mode) is available.
When both modules insert their positive voltages into the multilevel output, for instance, the inductor can magnetise or freewheel. No switching state can demagnetise it at that output voltage (Table~\ref{tab:words}). At other levels the controller can often select a bypass that permits a complete transfer without changing the ideal series voltage.}

\begin{table}[!t]\centering
\caption{Output and inductor voltages for {the} 64 gate combinations {with complementary end gates}}
\label{tab:words}
\setlength{\tabcolsep}{2.4pt}
\renewcommand{\arraystretch}{1.05}
\begin{tabular*}{\columnwidth}{@{\extracolsep{\fill}}ccccccccc@{}}
\toprule
& \multicolumn{3}{c}{Series gates} & \multicolumn{4}{c}{$v_{\mathrm{L}}$ for $B$} & Transfer\\
\cmidrule(lr){2-4}\cmidrule(lr){5-8}
$v_{\mathrm{o}}$ & $h$ & $A$ & $k$ & 00 & 01 & 10 & 11 & \\
\midrule
$+\varSigma$ & 0 & 11 & 1 & F & $+V_2$ & $+V_1$ & $+\varSigma$ & ---\\
\addlinespace[2pt]
$+V_1$ & 0 & 11 & 0 & F & $+V_2$ & $+V_1$ & $+\varSigma$ & ---\\
 & 0 & 10 & 1 & $-V_2$ & F & $+\delta$ & $+V_1$ & $1\to2$\\
\addlinespace[2pt]
$+V_2$ & 1 & 11 & 1 & F & $+V_2$ & $+V_1$ & $+\varSigma$ & ---\\
 & 0 & 01 & 1 & $-V_1$ & $-\delta$ & F & $+V_2$ & $2\to1$\\
\addlinespace[2pt]
$+\delta$ & 0 & 10 & 0 & $-V_2$ & F & $+\delta$ & $+V_1$ & $1\to2$\\
\addlinespace[2pt]
$0$ & 1 & 10 & 1 & $-V_2$ & F & $+\delta$ & $+V_1$ & $1\to2$\\
 & 0 & 01 & 0 & $-V_1$ & $-\delta$ & F & $+V_2$ & $2\to1$\\
 & 1 & 11 & 0 & F & $+V_2$ & $+V_1$ & $+\varSigma$ & ---\\
 & 0 & 00 & 1 & $-\varSigma$ & $-V_1$ & $-V_2$ & F & ---\\
\addlinespace[2pt]
$-\delta$ & 1 & 01 & 1 & $-V_1$ & $-\delta$ & F & $+V_2$ & $2\to1$\\
\addlinespace[2pt]
$-V_2$ & 0 & 00 & 0 & $-\varSigma$ & $-V_1$ & $-V_2$ & F & ---\\
 & 1 & 10 & 0 & $-V_2$ & F & $+\delta$ & $+V_1$ & $1\to2$\\
\addlinespace[2pt]
$-V_1$ & 1 & 00 & 1 & $-\varSigma$ & $-V_1$ & $-V_2$ & F & ---\\
 & 1 & 01 & 0 & $-V_1$ & $-\delta$ & F & $+V_2$ & $2\to1$\\
\addlinespace[2pt]
$-\varSigma$ & 1 & 00 & 0 & $-\varSigma$ & $-V_1$ & $-V_2$ & F & ---\\
\bottomrule
\end{tabular*}
\par\smallskip
\parbox{\columnwidth}{\footnotesize
{For} $V_1>V_2$, $\varSigma=V_1+V_2$ and $\delta=V_1-V_2$. {Positive entries denote magnetisation, negative entries denote demagnetisation}{,} {and F denotes freewheeling}. The {last column gives} the {direction of a complete} transfer at fixed $(h,A,k)$.}
\end{table}

\begin{figure*}[!t]
  \centering
  \includegraphics[width=\textwidth]{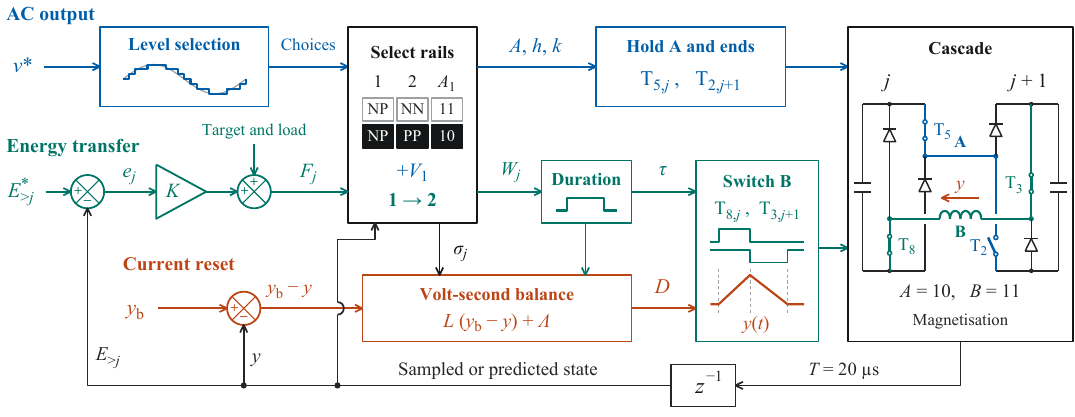}
  \caption{{The AC output voltage controller (common mode on the module level, blue) selects a voltage level. Both rows give $+V_1$. Only the highlighted row {permits forward transfer}. The {inter-module} energy {exchange} controller ({differential mode on the module level}) sets the pulse duration and the current controller (red) adjusts the duty ratio.}}
  \label{fig:control}
\end{figure*}

\subsection{Output {and} Inductor {Voltages}}
{Let} $I$ {flow} from X to Y {and} $v_{\mathrm{o}}=v_{\mathrm{Y}}-v_{\mathrm{X}}$. {The diodes support} $x$ to the right on A and $y$ to the left on B (Fig.~\ref{fig:paths}). {The conducting states} require
\begin{equation}
 y>0,\qquad x=I+y>0 .
 \label{eq:sector}
\end{equation}
{The load current can reverse. If either} branch current {vanishes, its} diode can {cease to conduct}.

The end bits $h$ {at X and} $k$ {at Y} select {rail} N (0) or P (1). {At~X,} $(\mathrm{T}_{2,1},\mathrm{T}_{3,1})$ receive $(1-h,h)$. {At~Y,} $(\mathrm{T}_{5,2},\mathrm{T}_{8,2})$ {receive} $(k,1-k)$. The internal {gates form two} pairs,
\begin{align*}
 A=(a,b)&=(\mathrm{T}_{5,1},\mathrm{T}_{2,2}),&
 B=(c,d)&=(\mathrm{T}_{8,1},\mathrm{T}_{3,2}).
\end{align*}
The ideal conducting states {give}
\begin{align}
 v_{\mathrm{o}}&={(a-h)V_1+(b+k-1)V_2},\nonumber\\
 v_{\mathrm{L}}=L\dot y&={(a+c-1)V_1+(b+d-1)V_2} .
 \label{eq:map}
\end{align}
{Changing} $B$ {alone leaves} {$v_{\mathrm{o}}$} {unchanged}. The {controller can insert or bypass each capacitor} (Fig.~\ref{fig:ac}) {and select any of the four inductor voltages in the corresponding row of Table~\ref{tab:words}}.

Only $A=10$ and $A=01$ admit both signs of $v_{\mathrm{L}}$. For $A=10$, {$B=11$} {draws energy} from Module~1 {and} {$B=00$} {delivers it} to Module~2. With $A=01$, the {same} sequence reverses the transfer. {Setting} $B=(1-a,1-b)$ lets the current freewheel. At either {extreme of the} series {voltage} the controller must defer {a complete} transfer.

{A differential pulse uses the voltage difference instead of one full capacitor voltage}. For $V_1>V_2$, {the sequence} $B=10,00$ causes buck transfer from Module~1, {and} $B=11,01$ {gives} boost transfer from Module~2.

\subsection{Coupled Windings}
\label{sec:magnetic}
{Coupled windings can} limit {circulation} between parallel {paths}~\cite{concha}. {In parallel interleaved converters, a single magnetic component can filter the line current and suppress circulating currents~\cite{gohil16}.} {Take} both {current references} to the right, {so} {$i_{\mathrm{A}}=I+y$} and $i_{\mathrm{B}}=-y$. The {common and differential components are} {$i_{\CM}=I/2$} {and} {$i_{\DM}=y+I/2$}. For {equal windings of self-inductance} {$L_{\mathrm{s}}$} {and signed mutual inductance} {$M$},
\begin{equation}
 L_{\mathrm{o}}=(L_{\mathrm{s}}+M)/2,\qquad
 L_{\mathrm{d}}=2(L_{\mathrm{s}}-M).
 \label{eq:modal}
\end{equation}
{Opposing windings} cancel the common magnetomotive force in the shared core~\cite{planar}. {Both} conductors still carry the branch currents.

{Equal windings also couple half} the transfer voltage {into} the output. {For unequal windings, let} {$v_{\mathrm{s}}$} and {$u$} denote the {series and transfer sums on the} right {of~\eqref{eq:map}}. Eliminating $\dot y$ from {the winding equations gives}
\begin{align}
 v_{\mathrm{o}}&={v_{\mathrm{s}}-\alpha u}-L_{\mathrm{o}}\dot I,\qquad
 \alpha=(L_{\mathrm{A}}-M)/L_{\mathrm{d}},\nonumber\\
 L_{\mathrm{d}}&=L_{\mathrm{A}}+L_{\mathrm{B}}-2M,\quad
 L_{\mathrm{o}}=(L_{\mathrm{A}}L_{\mathrm{B}}-M^2)/L_{\mathrm{d}} .
 \label{eq:mag}
\end{align}
Choosing {$M=L_{\mathrm{A}}$} {cancels the transfer term} and gives {$u=L_{\mathrm{d}}\dot y$. Then} {$L_{\mathrm{o}}=L_{\mathrm{A}}$} {and} {$L_{\mathrm{d}}=L_{\mathrm{B}}-L_{\mathrm{A}}>0$}. A drive can {use} a small $L_{\mathrm{o}}$. {A grid converter} can {distribute a} series reactor $L_{\mathrm{g}}$ {across the links}, e.g., with $L_{\mathrm{o}}=L_{\mathrm{g}}/(N-1)$ \cite{fang}.

\section{Output Voltage and Energy Control}
\label{sec:controller}
{The rail selection on Line~A and at the end gates fixes the ideal series voltage and the available transfer direction (Fig.~\ref{fig:control}).} {The controller} holds these gates fixed while it switches Line~B{.} {The total active time sets the energy transferred. The current controller adjusts the duty ratio to return the winding current to its target $y_{\mathrm{b}}$ at the end of each interval.}

\begin{figure*}[!t]
  \centering
  \includegraphics[width=\textwidth]{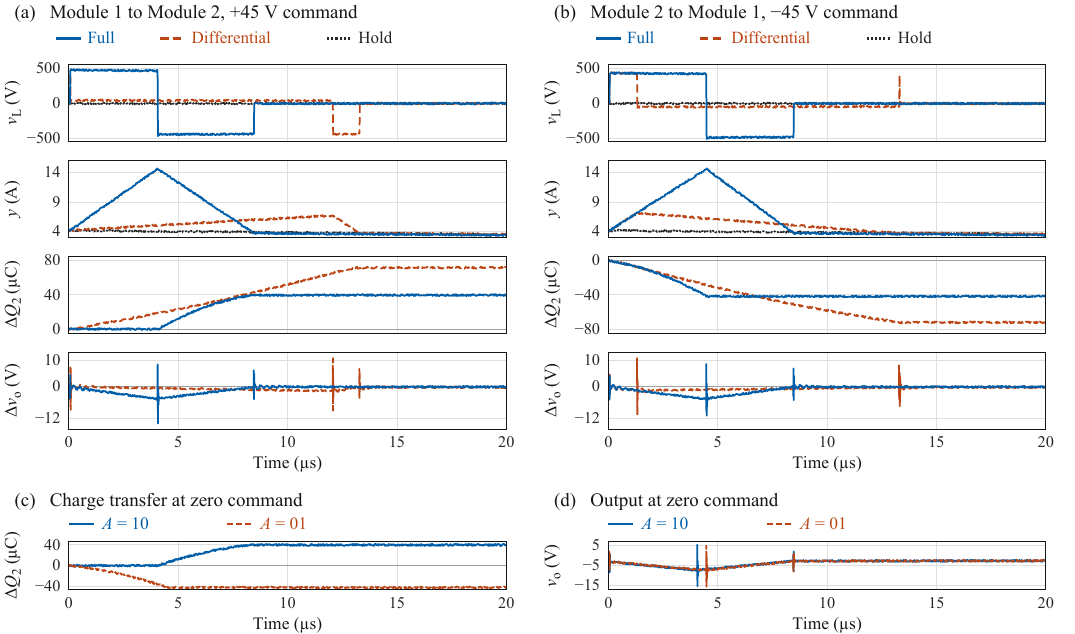}
  \caption{{{Two-module} transfer. (a), (b) Full and differential pulses at opposite series voltages. Changes in charge and output voltage refer to freewheeling at the same insertion. (c), (d) {Reversal of transfer} at zero commanded voltage.}}
  \label{fig:pair}
\end{figure*}

\subsection{Selection {of the Series Connections}}
Each pair of letters {names} the left and right rails of a module. NP adds {$V_k$}, PN subtracts it, and NN or PP bypasses the capacitor. Suppose the load requires $+V_1$ and Module~2 needs charge. {Both} NP--NN {and} NP--PP {supply} the load. {The~first gives} {$A=11$} {and blocks discharge of} the inductor into Module~2. The controller therefore {chooses} NP--PP, {which gives} {$A=10$}.

With N$=0$ and P$=1$, the rail pair {is} $(l_k,r_k)$. {The insertion} {$s_k=r_k-l_k$} gives {the ideal series voltage} {$\sum_k s_kV_k$}. The facing rails set $A_j=(a_j,b_j)=(r_j,1-l_{j+1})$ {at Link~$j$}. A bypass {that enables} one link {can} block the next. The controller therefore {compares} complete rail assignments {for} the requested {level}.

\subsection{{Energy Exchange}}
In our setup, Module~1, without loss of generality, connect to a voltage source. {Each} link {supplies the} modules to its right. {Let} $E_k=C_kV_k^2/2$ and $E_k^*$ {denote the stored and target energies.} {In the NP--PP example, the controller bypasses Module~2 and holds its energy target fixed. The load term and the target change in~\eqref{eq:cut} therefore vanish. The controller requests a fraction $K$ of the energy deficit,} $F_1=K(E_2^*-E_2)$.

{The} total energy {beyond Link}~$j$ is $E_{>j}=\sum_{k>j}E_k$. The {request covers a fraction of the deficit}, the target {change}{,} {and} the {expected load demand over} the {interval} {$T$},
\begin{align}
 e_j&=\sum_{k>j}(E_k^*-E_k),\nonumber\\
 F_j&=K e_j+\sum_{k>j}(\Delta E_k^*+T s_k V_k\hat I).
 \label{eq:cut}
\end{align}
The {last} term uses the predicted {load} current $\hat I$ and the charge balance of Li~et~al.~\cite{libinary}. The {allowed} direction $\sigma_j=a_j-b_j$ {is positive for} {$A_j=10$} {and negative for} {$A_j=01$}. If {$\sigma_j F_j>0$}, the controller sets $W_j=|F_j|$ subject to the {time} available and the peak limit $I_{\mathrm{lim}}$ {per} line. {Otherwise} $W_j=0$. The controller favours {small} voltage {errors, small unmet requests}{,} and few gate changes. {To compensate for conduction drops, it can compare predicted mean voltages over} $T$.

{With sampled feedback, a proportional--integral controller can} use $e_j$ {to request power} {$P_j$} {and set} {$F_j=T P_j$. Integral action corrects steady losses}.

\subsection{Pulse Timing}
{For a full pulse} the winding current {rises by} {$J$} {and returns to} $y_j$. {With} sender {and receiver voltages} $V_{\mathrm{s}}$ and $V_{\mathrm{r}}$,
\begin{equation}
 J=\sqrt{y_j^2+2W_j/L}-y_j,\quad
 t_{\mathrm{m}}=\frac{LJ}{V_{\mathrm{s}}},\quad
 t_{\mathrm{d}}=\frac{LJ}{V_{\mathrm{r}}}.
 \label{eq:timing}
\end{equation}
{The controller applies} {$B_j=11$} {for} {$t_{\mathrm{m}}$, then 00 for} {$t_{\mathrm{d}}$. The current freewheels for} the {rest of} {$T$}. Lengthening the active time $\tau=t_{\mathrm{m}}+t_{\mathrm{d}}$ {at} the same {ratio} transfers more energy. {The duty ratio $D$ refers only to the active time $\tau$.} {Volt-second balance} gives
\begin{equation}
 {D=\frac{t_{\mathrm{m}}}{t_{\mathrm{m}}+t_{\mathrm{d}}}},\qquad
 {\frac{V_{\mathrm{r}}}{V_{\mathrm{s}}}=\frac{D}{1-D}}.
 \label{eq:duty}
\end{equation}
{To restore} the current {to} $y_{\mathrm{b}}$ {despite losses}, the controller adjusts one switching time {so that}
\begin{equation}
 V_{\mathrm{s}}t_{\mathrm{m}}-V_{\mathrm{r}}t_{\mathrm{d}}
 =L(y_{\mathrm{b}}-y_j)+\varLambda_j ,
 \label{eq:reset}
\end{equation}
where $\varLambda_j$ {estimates} the {lost} volt-seconds. {A single} rise or fall can correct the current {when} a full {transfer cannot fit}.

\begin{table}[!hb]\centering
\caption{System parameters}\label{tab:params}
\setlength{\tabcolsep}{3pt}
\begin{tabular*}{\columnwidth}{@{\extracolsep{\fill}}lc@{}}\toprule
Parameter & Value\\
\midrule
Bulk capacitance & 470~µF\\
Bulk series resistance & 6~m$\Omega$\\
Local bypass &  220~nF\\
Line A & direct connection, only parasitic inductance\\
{Line} B & 180~{µH}\\
\midrule
\end{tabular*}

\end{table}

\section{Testing}
We studied several configurations. Table \ref{tab:params} lists the parameters. Two-module tests used floating capacitors {at 480~V} and {435~V} and a $180~\Omega$ load. The converter setup has one 480-V source {across} Module~1. {We precharge the other capacitors before switching}.

\subsection{Voltage {Commands and Feedback}}
{Both} strings {supply a} $1920~\Omega$ {load} with {a 50-Hz reference} of 1920~V peak. {The scheduler uses} {$T=20$~{µs}} and {$I_{\mathrm{lim}}=35$~A} per line. {All modules start} at 480~V. From 20~ms to 60~ms, the target {energies rise or fall} linearly. The final {voltage targets} are
\begin{align}
 \vect V_{6,\mathrm{f}}&=60~\mathrm{V}\,(8,11,7,9,5,10),\nonumber\\
 \vect V_{8,\mathrm{f}}&=15~\mathrm{V}\,(32,29,39,20,36,34,27,35).
 \label{eq:ratios}
\end{align}

\begin{figure*}[!t]
  \centering
  \includegraphics[width=\textwidth]{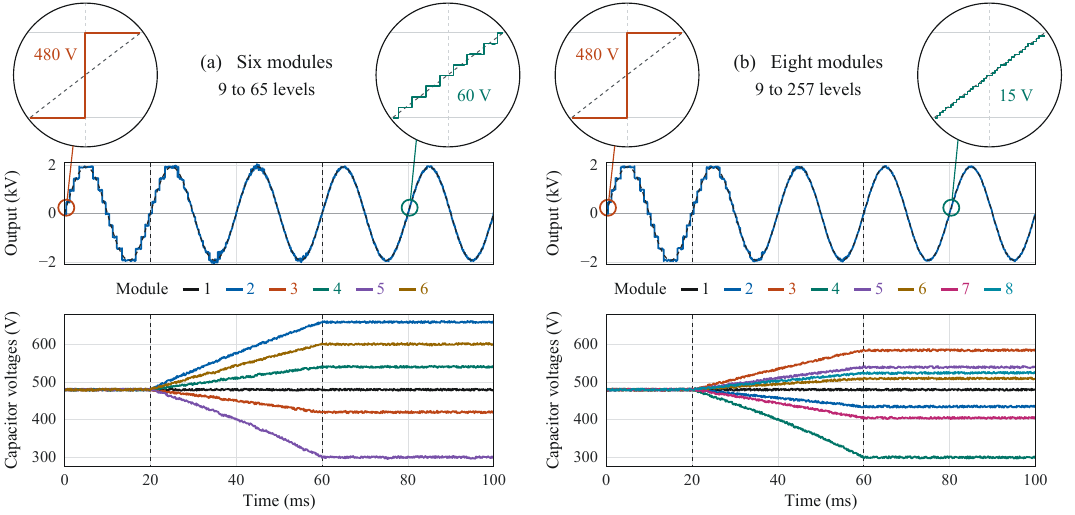}
  \caption{{{Transition from equal to unequal} capacitor voltages at {1920~V} peak. (a) Six modules. (b) Eight modules with calibrated references. The insets compare the first 0.8~ms of the first and fifth cycles. Blue traces {show} the mean output per dwell. Dashed lines {mark} the reference and the energy ramp.}}
  \label{fig:transition}
\end{figure*}

\section{{Results}}
\label{sec:results}
\subsection{{Transfer at Constant Output Voltage}}
At zero output {command the bypasses determined the direction of transfer} (Fig.~\ref{fig:pair}). {Relative} to freewheeling, Module~2 gained 39.75~µC with $A=10$ and lost 41.96~µC with $A=01$. The mean terminal voltages differed by about 1~mV despite a common conduction drop of 3.7~V.

\begin{figure*}[!t]
  \centering
  \includegraphics[width=\textwidth]{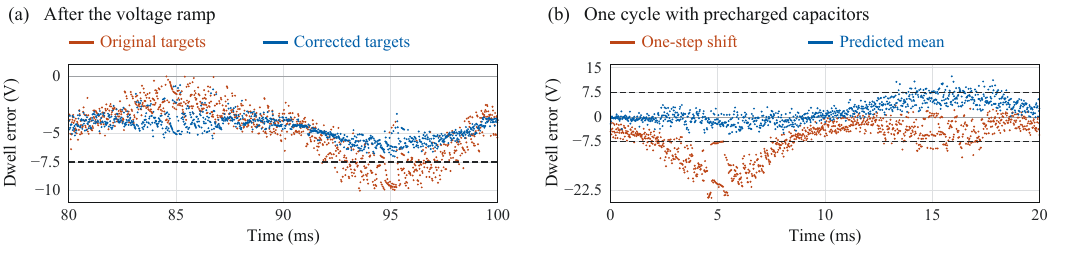}
  \caption{{{Eight-module voltage error per dwell}. (a) Final period {of} the energy ramp {test} with and without {calibration}. (b) Separate precharged {periods} with a fixed one-step shift or selection by predicted mean voltage. Dashed lines {show} the half-step limits within each plotting range.}}
  \label{fig:compact}
\end{figure*}

\begin{figure*}[!t]
  \centering
  \includegraphics[width=\textwidth]{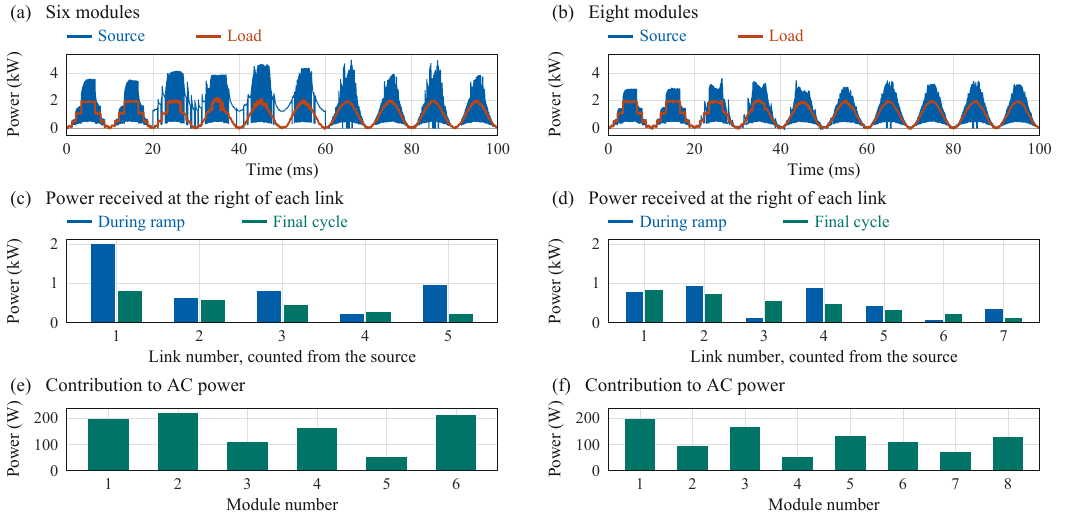}
  \caption{{Power during the {transition} in Fig.~\ref{fig:transition}. (a), (b) Source and load power {per} dwell. (c), (d) {Mean power} received {through} each link. (e), (f) Contribution of each module to the final mean load power, including {its} outgoing Line~A {drop}.}}
  \label{fig:power}
\end{figure*}

The bypass also {affects commutation. Changing} the bypass of Module~4 {in} a {six-module string restored} the {link} current to 1.98~A {instead of} 1.50~A. {The output} peak {rose} from 174~V to 714~V, {although the} dwell means differed by only 0.6~V.

\subsection{Output Resolution and Accuracy}
{With equal voltages, six modules} reached 13 levels over $\pm2880$~V and {eight modules reached} 17 over $\pm3840$~V. At the {common} peak {of 1920~V}{,} both {used} nine levels. {After the transition, the step size fell from} 480~V {to} 60~V {with six modules and to} 15~V {with eight} (Fig.~\ref{fig:transition}). {In the} eight-module string, opposing 525~V and 510~V produces a 15-V step {without a low-voltage capacitor}.

\begin{table}[!b]\centering
\caption{Final cycle {of the five-cycle tests} at 1920~V peak}\label{tab:accuracy}
\setlength{\tabcolsep}{2.6pt}
\begin{tabular*}{\columnwidth}{@{\extracolsep{\fill}}lrrr@{}}\toprule
{String} & Levels & Peak error (V) & $\mathrm{THD}_{50}$\\
\midrule
Six, 470~{µF} &65&9.8&0.41\%\\
Six, 100~{µF} &65&20.6&0.44\%\\
Eight, {470~{µF}} &257&7.0&0.07\%\\\bottomrule
\end{tabular*}
\par\smallskip\parbox{\columnwidth}{\footnotesize Peak error is the {largest absolute deviation of} a dwell {mean from the commanded level. A missed visit need not remove} a level {from} the {count}.}
\end{table}

Calibration of the duty cycles cut the largest mean capacitor error from 1.86~V to 0.17~V. {The calibrated eight-module string reached all 257 levels and met the half-step tolerance on every one of the thousand visits in the final cycle (Fig.~\ref{fig:compact}(a)). Every visit in the preceding cycle also met the tolerance.} {The final cycle left} 0.48~V {of margin.} {In the calibrated run,} {voltage} distortion through the 50th harmonic fell from 8.355\% {in the first cycle} to 0.07\% {in the final cycle.} The broadband residual was 0.87\%. {At 470~{µF} per module, calibration reduced final-cycle distortion through the 50th harmonic from 0.09\% to 0.07\% (Table~\ref{tab:accuracy}).}

\begin{figure*}[!t]
  \centering
  \includegraphics[width=\textwidth]{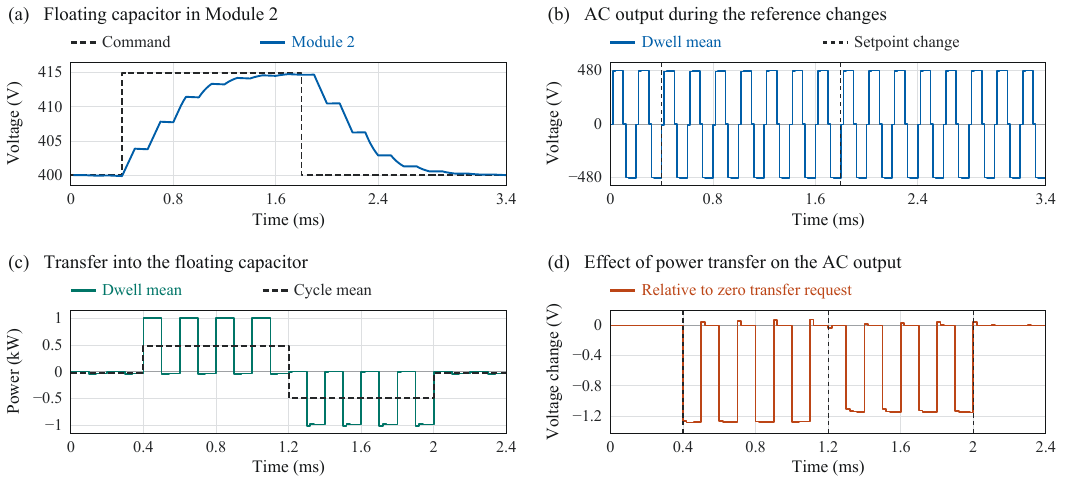}
  \caption{{{Sampled feedback under} the same three-level output command. (a), (b) Voltage {reference} step on the {bypassed module}. (c), (d) {Power reversal}. Positive power charges Module~2. Panel (d) {compares} dwell {means with those at} zero requested transfer.}}
  \label{fig:reverse}
\end{figure*}

In {a separate} precharged {eight-module test with detailed} {switching} {devices}, the fixed {one-step} shift {gave} 223 levels and 341 {misses}.

{Selection by predicted mean voltage} reached {all} 257 levels {but} missed {the tolerance on} 63 visits, all in the negative half-cycle (Fig.~\ref{fig:compact}(b)). The schedules also differ in initial current, loss estimates{,} and {cost} weights. {With prediction, $\mathrm{THD}_{50}$} {was 0.1\%}, the {broadband residual was 3.0\%}{,} and {the} instantaneous {voltage} magnitude reached 3.63~kV.

\subsection{Power Flow {and} Capacitor Sizing}
{Link power equals the receiving voltage between A} and {B times} {$y$}. The six-module {ramp added} 47.4~J to the {capacitors in 40~ms}. Charging {required} 1.2~kW of the {2.2~kW} source power (Fig.~\ref{fig:power}). The eight-module {ramp kept the total nominal energy constant. The source supplied} 1.0~kW and {the load drew} 0.963~kW {on average}.

\begin{figure*}[!t]
  \centering
  \includegraphics[width=\textwidth]{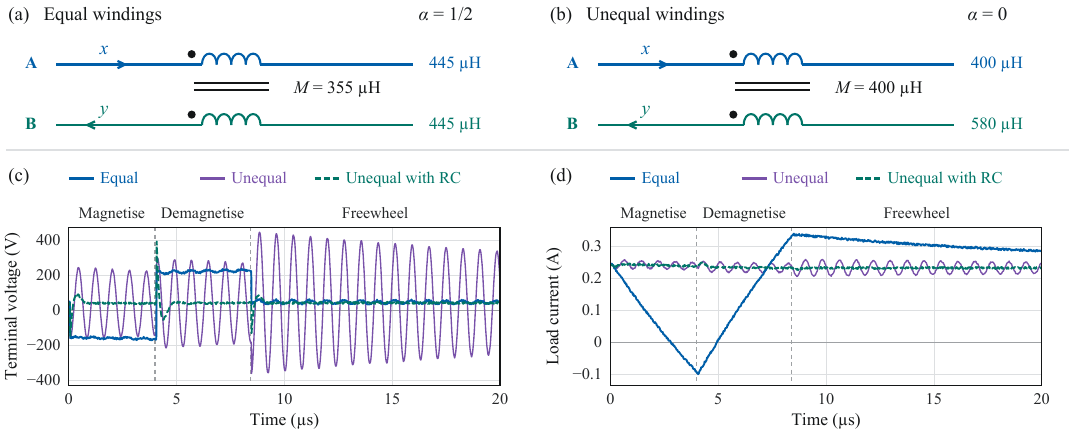}
  \caption{{Forward transfer at a 45-V command. (a), (b) {Equal and unequal windings with} $L_{\mathrm{o}}=400$~{µH} and $L_{\mathrm{d}}=180$~{µH}. (c) Terminal voltage. (d) {Load} current. {Dashed traces include} a series RC branch across the output of the unequal pair.}}
  \label{fig:magnetic}
\end{figure*}

In the final {eight-module} cycle, Module~1 {supplied} 199.5~W {directly} to the 961.2~W load. Link~1 {delivered} 830.5~W to the {remaining} modules.  {In the single-source cascade, the same energy can pass through several links. Summing the receiving powers therefore counts that energy more than once.} The sum of mean receiving powers {reached} 2.5 times the load power {with six modules and 3.4 times with eight}. {The rms differential current was} 6.75~A {with six modules} and 6.8~A {with eight. It accounted for 99.7\% of the} squared line current in both strings. {The} common {component} was 354~mA rms per line.

The {charge swing sets the} storage {requirement}~\cite{storage}. Parallel {connection reduces} ripple in equal-voltage strings~\cite{sym,cap}. Here {reducing} the capacitance {to} 100~{µF} {still} gave {65 levels with six modules}. At 47~{µF} five visits failed. {Recalibration} at 330~{µF} recovered 257 levels with eight modules {but left} only 0.25~V of margin.

\subsection{Closed-Loop Voltage Regulation}
Module~1 {supplied} a 5-kHz sequence of zero and $\pm480$~V. Module~2 {followed} a {reference step} from 400~V to 415~V {and back. Its} voltage reached 414.7~V {and} returned to 400.0~V (Fig.~\ref{fig:reverse}). {Only} alternate half-cycles {admitted each} {direction. Module~2 absorbed} 486~W {at a request of} $+1$~kW {and delivered} 493~W {at} $-1$~kW. The dwell means {deviated by} at most 1.29~V {from the zero-transfer case}.

We then bypassed Module~1 and inserted Module~2 at $\pm400$~V. {Halving} the {resistance from} $720~\Omega$ {to} {$360~\Omega$} {reduced} the cycle mean {of the capacitor voltage} to 399.1~V. {Feedback restored it} to 400.0~V. 

{\widowpenalty=10000 {After the load step} from $1920~\Omega$ to $960~\Omega$, {the peak} capacitor {error was} 0.33~V {with six modules} and 0.3~V {with eight}. All {errors fell below} 5~mV by 3.2~ms. The {eight-module output still differed from its} ideal {insertion by 18.6}~V, {more than} {one} step. {Correcting} capacitor voltages alone cannot {remove} the series {drop}.\par}

\subsection{Coupled {Windings}}
{For a} 45-V command, equal windings {gave} mean terminal voltages {of} $-160$~V during magnetisation and 220~V {during demagnetisation. Setting} $M=L_{\mathrm{A}}$ {narrowed the gap as predicted by~\eqref{eq:mag}. The mean rose to} 42.2~V {during magnetisation} and {fell to} 44.9~V {during demagnetisation.} {With unequal windings and $M=L_{\mathrm{A}}$, the} load current {stayed positive} (Fig.~\ref{fig:magnetic}{(d)}).

A {damping} branch of $2.2~\mathrm{k}\Omega$ and 330~pF reduced the rms deviation over the last 10~{µs} from 242~V to 3.2~V. The instantaneous peak still reached 392~V.

\section{Conclusion}
Various module topologies can add additional functionalities to cascaded converters. Representatives of that development can even incorporate switched-capacitor and switched-inductor functionalities into cascaded bridge structures, which can operate simultaneously with the multilevel output generation.
These features enabled practical high-resolution asymmetric multilevel converters that could overcome the problems of accurate module voltage control to reach the exponential growth of output voltage levels as promised by the general concept of asymmetric multilevel conversion.

However, all these options increased the number of individually controllable transistors per module. We present a four-transistor module, i.e., as many transistors as a conventional H bridge, with full inter-module buck--boost functionality to operate and balance an asymmetric multilevel converter.
The challenge we identified is a tight interaction between concurrently running multilevel output generation and dc/dc operation.
In contrast to previous module circuits with such functionality, not all multilevel output states of a module (common mode locally) enable all necessary states of magnetisation control of the inter-module switched inductor (locally differential mode). Thus, the dc/dc operation must be arranged appropriately around the output generation in both the module state space and in time.

With the presented control, our system could generate high voltage granularity and maintain it to enable high-fidelity multilevel output voltage.


\end{document}